\documentclass[aps,preprint,superscriptaddress,amsmath,amssymb]{revtex4-2}

\usepackage[utf8]{inputenc}
\usepackage[T1]{fontenc}
\usepackage{graphicx}
\usepackage{bm}
\usepackage{xcolor}
\usepackage{hyperref}

\begin{document}

\title{Translational-rotational dynamics of spheroidal Mie particles driven by counter-propagating Gaussian beams}

\author{E.~N. Bulgakov}
\affiliation{Kirensky Institute of Physics, Federal Research Center KSC SB RAS, 660036 Krasnoyarsk, Russia}

\author{A.~E. Ershov}
\affiliation{Institute of Computational Modelling SB RAS, 660036 Krasnoyarsk, Russia}

\author{Y.~O. Mashinets}
\affiliation{Institute of Computational Modelling SB RAS, 660036 Krasnoyarsk, Russia}

\author{V.~S. Gerasimov}
\affiliation{Institute of Computational Modelling SB RAS, 660036 Krasnoyarsk, Russia}
\affiliation{International Research Center of Spectroscopy and Quantum Chemistry, Siberian Federal University, 660041 Krasnoyarsk, Russia}

\author{D.~N. Maksimov}
\affiliation{Kirensky Institute of Physics, Federal Research Center KSC SB RAS, 660036 Krasnoyarsk, Russia}

\begin{abstract}
We numerically investigate dynamics of spheroidal Mie particles driven by two coherent monochromatic counter-propagating circularly polarized Gaussian beams. It is demonstrated that under variation of the size of the particles or the power of the beam the terminal dynamic picture undergoes a sequence of transitions leading to off-axial limit-cycle attractors. These attractors correspond to orbital rotation of the particle around the beam axis. Numerical values of beam power and particle sizes leading to off-axial limit-cycle attractors are calculated through full-wave simulation of Mie scattering with spheroidal particles.
\end{abstract}


\maketitle
\newpage
\section{Introduction}
Optical tweezers represent a class of tools that enable the manipulation of sub-micron-scale objects by means of tightly focused light beams~\cite{Polimeno2018, Pesce2020}. Trapping of a dielectric particle is accomplished via optical forces that draw the particle toward the region of maximum intensity, provided that the particle's permittivity exceeds that of the surrounding medium.
In conventional optical trapping configurations, the optical gradient force~\cite{Sukhov2017, Toftul2024a} suppresses lateral displacement by pushing the particle toward a stable equilibrium position located on the beam axis. However, this equilibrium configuration is not the only dynamical regime accessible to the trapped particle. Because the optical forces exerted on a spherical Mie particle are inherently non-conservative~\cite{Sukhov2017}, the axial equilibrium point does not correspond to a minimum of a potential energy function. Consequently, under specific conditions the dynamical system can undergo a Hopf bifurcation, giving rise to limit-cycle attractors that manifest as stable orbital rotation of the particle about the beam axis~\cite{Svak2018, Simpson2021}, while longitudinal displacement is suppressed owing to the equal intensities of the counter-propagating beams.

\begin{figure}
 \centering
\includegraphics[width=0.49\textwidth,angle=0]{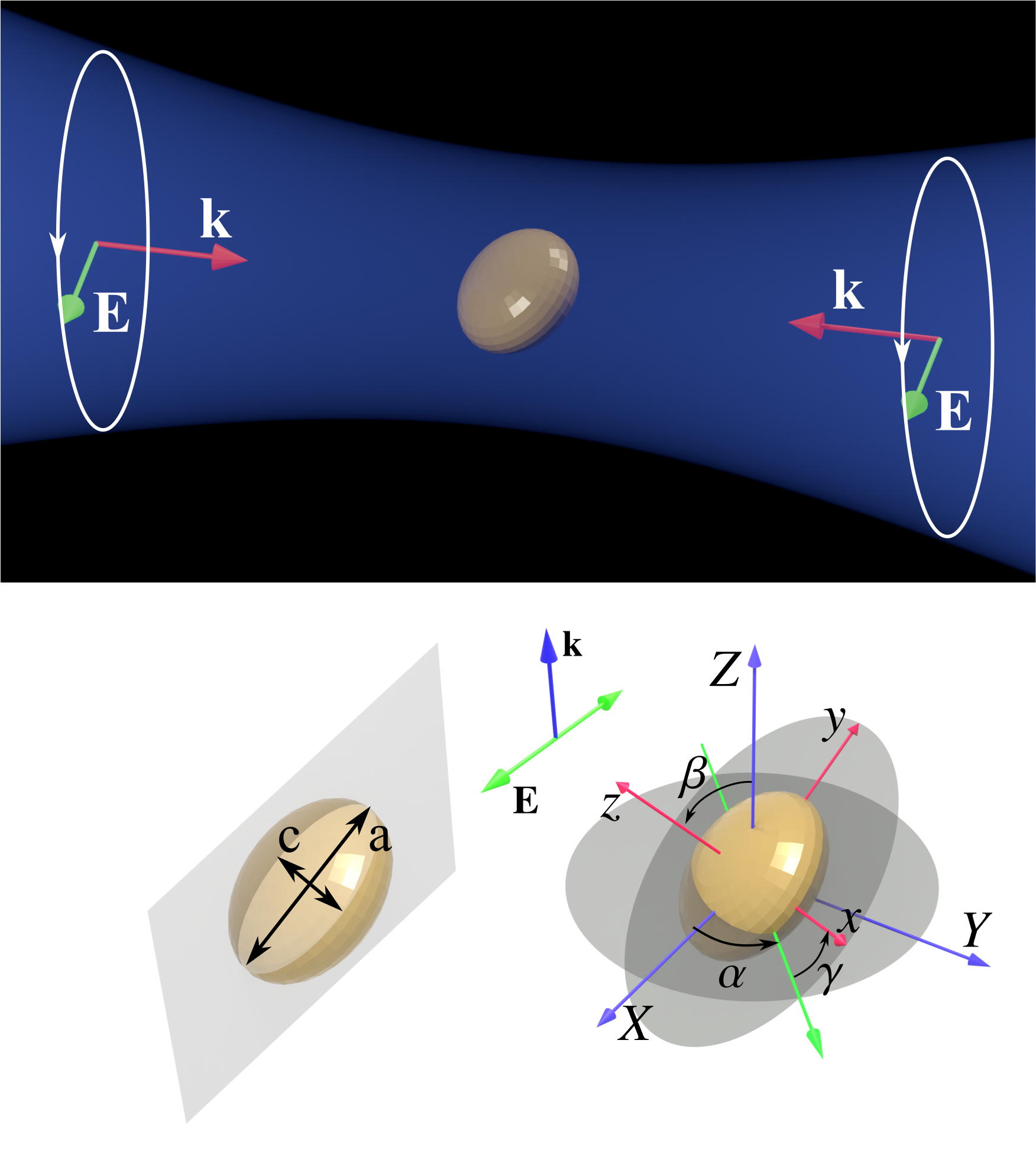}
\caption{Schematic of the studied system. (a) Counter-propagating Gaussian beams of circular polarization interacting with a dielectric spheroidal particle. (b) Cross-sectional view of the particle with its geometric parameters indicated. (c) Definition of the Euler angles employed to describe the particle's rotation.} 
\label{fig1}
\end{figure}

To date, the phenomenon of lateral orbital motion has been almost exclusively studied for spherical particles~\cite{Svak2018, Simpson2021, Brzobohaty2023}. For non-spherical or anisotropic particles, however, the dynamical behavior can become considerably richer owing to the coupling between rotational and translational degrees of freedom~\cite{Yan2007, Xu2008, Simpson2010, Simpson2014, Chang2014, Jakl2014, Li2015, Qu2015, Mitri2017}. 
In such cases, a complete dynamical description necessitates the inclusion of optical torques~\cite{He2025}. When the particle symmetry is broken~\cite{Shi2020, Zhang2024}, the trapped object may display continuous rotation~\cite{Li2016, Reimann2018, donato2018optical, Nalimov2020, Edlund2022, Zielinska2023, zielinska2024long}, tumbling~\cite{Mihiretie2012}, or oscillatory dynamics~\cite{Mihiretie2014, Loudet2014, Hoang2016, Petkov2017, Arita2020}. The use of circularly or elliptically polarized beams enables the transfer of spin angular momentum~\cite{Bliokh2015, Shi2016} into the proper rotation of a non-spherical particle~\cite{Brzobohaty2015, Kuhn2017a, Hu2023, Maslov2024}, thereby opening avenues for potential applications in micromachines~\cite{Kuhn2017, Bruce2020}.

In our previous work~\cite{Bulgakov2025} we investigated the orbital rotation of a spheroidal submicron particle within the field formed by two counter-propagating circularly polarized Gaussian beams. It was demonstrated that, in addition to the orbital motion, the spheroidal particle simultaneously underwent rotation about its equatorial axis. Two distinct dynamic regimes were identified. It was established that the orbital motion could be accompanied by rapid proper rotation, the angular velocity of which exceeded that of the orbital rotation by an order of magnitude. Alternatively, the orbital and proper rotations can be synchronized. In this work, we further investigate orbital rotation of ellipsoidal particles by focusing on the effect of the beam power and the particle's size. We shall focus on lateral motion that limits to off-axial limit cycle attractors, which correspond to stable orbital rotation of the particle around the beam axis.

\section{Results}

The system under scrutiny is depicted in Fig.~\ref{fig1}. It represents a spheroidal dielectric particle illuminated by counter-propagating coherent laser beams of circular polarization. In the subsequent analysis, the object of study is a dielectric spheroid characterized by a permittivity $\epsilon=12$ and density $\rho=2000~\mathrm{kg/m^3}$. The geometry of the particle is governed by the ratio of its polar ($a_z$) to equatorial ($a_x$) semi-axes, set to $a_z/a_x=0.7$. The surrounding medium is a low vacuum with viscosity $\nu=4\cdot 10^{-7}~\mathrm{Pa\cdot s}$. We employ paraxial Gaussian beams operating at $\lambda=1.55~\mu\mathrm{m}$ with a beam waist of $w_0=5\lambda/\pi$. The dynamics is described in terms of the Cartesian coordinates, and Euler's angles, as shown in Fig.~\ref{fig1}.

In what follows, we present numerical results on the various dynamical regimes that emerge as the beam intensity and particle size are varied. In the presented numerical simulations, the optical and mechanical subproblems are treated in a coupled manner, wherein the influence of the optical field on the mechanical degrees of freedom is explicitly accounted for. The mechanical dynamics is computed by integrating Newton's second law of motion together with Euler's equations using the LSODE solver~\cite{Hindmarsh1983}, with viscous dissipation incorporated following the approach by Perrin~\cite{Perrin1934}. The optical scattering problem is solved with application of the extended boundary condition method~\cite{Barber1975, Kristensson2016}. 

\begin{figure*}
\begin{center}
\includegraphics[width=0.6\textwidth]{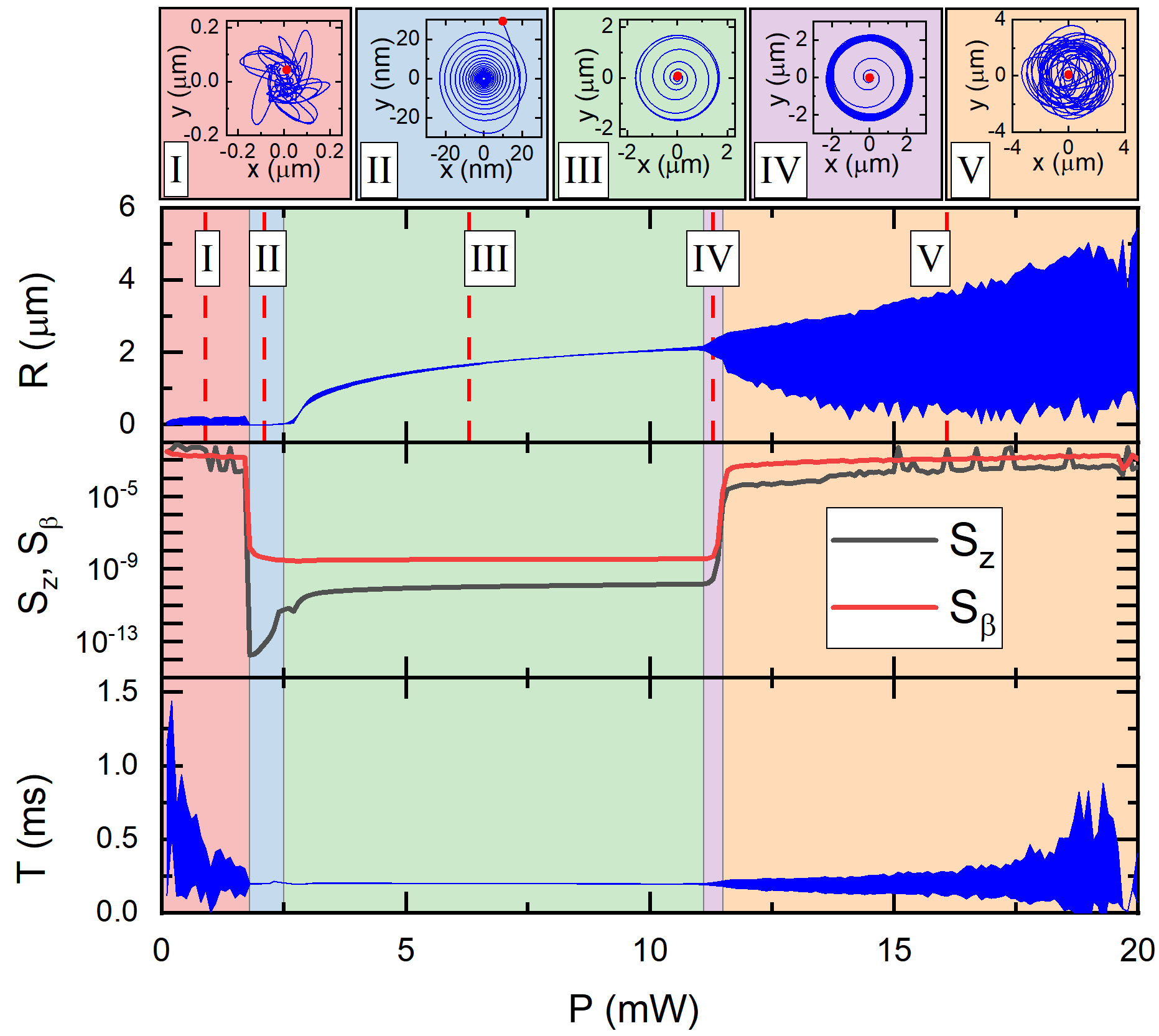}
\caption{Particle motion characteristics under variation of incident power for $a_z=0.25~{\rm \mu m}$. The three main panels show, from top to bottom: the orbit radius (R), where the shaded region indicates the range of possible radii depending on initial conditions; the stability indicator, with the red and gray lines corresponding to stability with respect to the angle $\beta$ and the axial $z$-coordinate, respectively; and the orbital period (T), with the blue shaded region representing the range of possible values. The background colors mark five distinct power ranges corresponding to different regimes of particle motion. For the center of each regime, examples of particle trajectories in the $x0y$ projection are shown in separate panels, with the background color matching that of the respective regime in the main graph.}
\label{fig2}
\end{center}
\end{figure*}

We start from particle with $a_z=0.25~{\rm \mu m}$. To characterize the dynamic regimes in Fig.~\ref{fig2} we show the dependence of the mean orbital radius, i.e. displacement from the coordinate origin in the $x0y$-plane. In regard to longitudinal motion, the particle is typically attracted to the beam hot-spot, $z=0$. At the same time, as found in our previous work~\cite{Bulgakov2025}, the polar axis of the spheroid tends to collapse onto the transverse $xOy$ plane, $\beta=\pi/2$, and the rotation of the particle is solely described by angle $\alpha$. The motion with respect to variables $z$ and $\beta$ is suppressed while variable $\gamma$ is decoupled from the other dynamic variables due to the symmetry of the spheroid and stabilized by viscous friction. To qualify the stability of the motion we introduce
\begin{equation}
S_z= \frac{1}{\lambda}\sqrt{\frac{1}{T}\int_0^T \left(z(t) - \bar z \right)^2 dt}
\end{equation}
for the longitudinal variable $z$, and
\begin{equation}
S_\beta= \frac{1}{\pi}\sqrt{\frac{1}{T}\int_0^T \left(\beta(t) - \bar \beta \right)^2 dt}
\end{equation}
for angle $\beta$. Here $\bar z$ and $\bar \beta$ are average value over time.
The period of orbital rotation $T$ is calculated as the time elapsed between two consecutive instants when the particle crosses the $x0z$ plane while moving along its closed orbital path. In our simulations we vary intensity in the range $P\in[0, 20]~{\rm mW}$. As shown in Fig.~\ref{fig2} five distinct dynamic regimes are observed. With the low intensity $P\in[0.1,1.8]~{\rm mW}$ the optical force is insufficient for trapping and the particle performs erratic motion around the origin of the coordinate system in domain (I). In domain (II), $P\in[1.8,2.5]~{\rm mW}$, the particle is trapped, which corresponds to a fixed-point attractor at $x=0, y=0, z=0$. The transition to domain (III), $P\in[2.5,11]~{\rm mW}$, corresponds to Hopf bifurcation and the particles performs orbital rotation in the $x0y$. This regime corresponds to an off-axial limit-cycle attractor. The orbital rotation is synchronized with the proper rotation in angle $\alpha$. With a further increase of intensity the motion becomes delocalized with respect to variables $z$ and $\beta$ in domain (IV). The limit cycle attractor, however, persists. Finally, at larger intensities $P\in[11.5,20]$, in domain (V) the motion becomes chaotic. In domains (II-V) the particle also performs proper rotation with respect to angle $\alpha$ at angular velocities much higher than the angular velocity of the orbital rotation, as predicted in~\cite{Bulgakov2025}.

With particle of the size $a_z=0.45~{\rm \mu m}$ the dynamic picture is different, as shown in Fig.~\ref{fig4}a. At low intensity the system exhibits a fixed-point attractor in the origin of the coordinate system (I). At intermediate intensity $P= 0.5~{\rm mW}$ we observed coexistence of a fixed-point and a limit-cycle attractors, (II) and (III), correspondingly. Finally, at higher intensities the fixed point attractor vanishes and only the off-axial limit-cycle attractor persists. In a limit cycle attractor the motion is always phase synchronized, i.e. the particle performs proper rotation in variable $\alpha$ with the same period $T$ as its orbital rotation. Throughout the chosen power range motion remains stabilized with respect to $z$ and $\beta$.

Finally, we examine the sequence of dynamic regimes by changing the size of the particle while keeping the beam power $P={0.42}~{\rm mW}$. The results are shown in Fig.~\ref{fig4}b. Starting at small size particles we first observe a fixed-point attractor in domain (I). With increasing the power we observe transition to domain (II) corresponding to an off-axial limit cycle attractor. Note that the position of longitudinal equilibrium changes to $z=\lambda/4$, that is the particle stabilizes at the node of a traveling wave propagating in the $z$-direction. In domain (III) the limit-cycle attractor collapses and we again have fixed-point attractor in the nodal position. In domain (IV) the position of the fixed-point attractor shifts back to the origin of the coordinate system. In domain (V) a phase-synchronized limit-cycle attractor is observed. Finally, in domain (VI) the limit-cycle attractor is destroyed. The particle gradually drifts from the axis of the beam at decreasing velocity due to viscous friction. For all sizes and $\beta=\pi/2$ in the attractors.

\section{Conclusion}

\begin{figure*}
\begin{center}
\includegraphics[width=110mm]{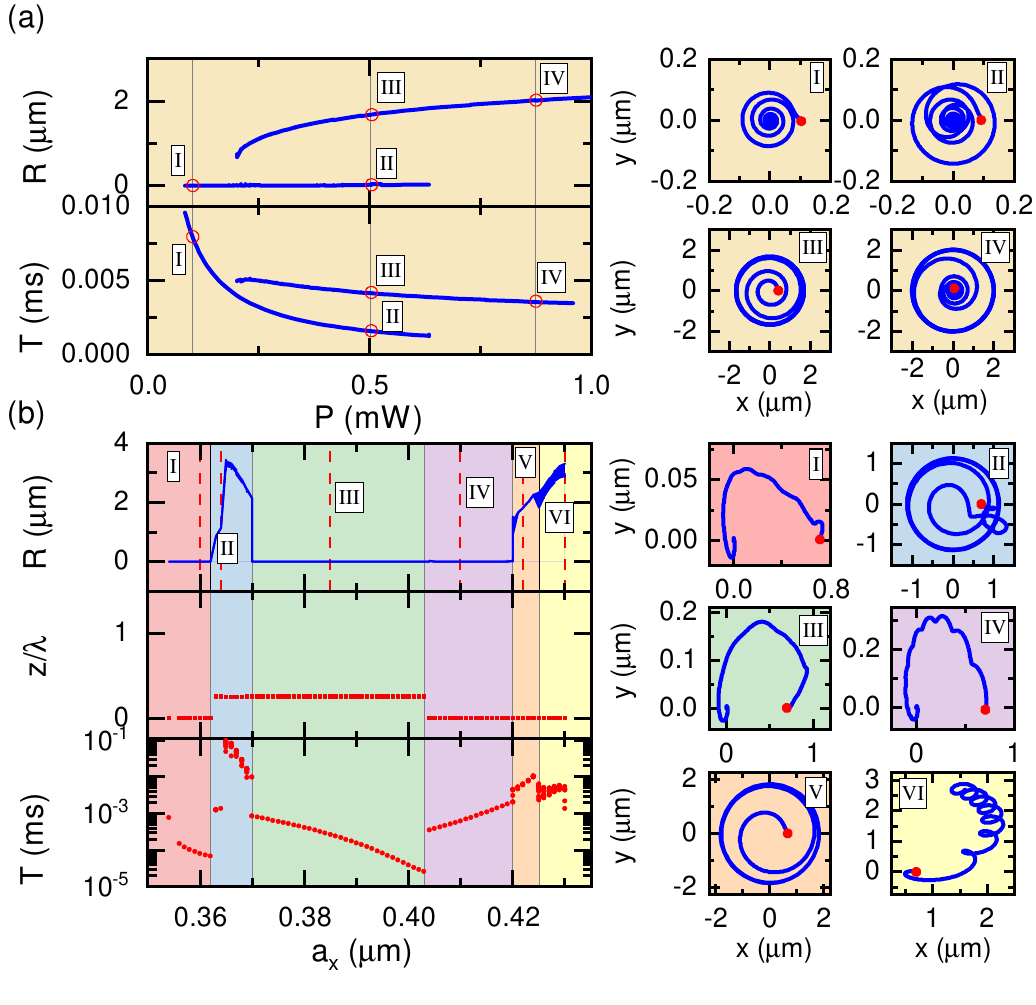}
\caption{(a) Same as in Fig.~\ref{fig2} but for the particle size $a_z = 0.45~\mu\text{m}$. The bottom panels show the dependence of the particle's orbital radius (upper subpanel) and orbital period (lower subpanel) on the incident radiation power. Red circles marked with Roman numerals (I--IV) indicate specific power values. The top panels present four example trajectories in the optical field, corresponding to the marked points in the graphs below; in each trajectory, the red circle denotes the starting point. (b) Sequence of dynamic regimes as a function of the particle size, at fixed power $P = 0.42~\text{mW}$. The bottom panels (from top to bottom) display the orbital radius, the longitudinal position along the $z$-axis, and the rotation period versus the semi-major axis of the spheroid. Coloured regions on these plots, labelled with Roman numerals (I--VI), correspond to distinct parameter ranges. The top panels show six example trajectories, colour-coded to match the respective regions in the graphs below.}
\label{fig4}
\end{center}
\end{figure*}

We numerically considered dynamics of spheroidal Mie particles driven by two coherent monochromatic counter-propagating Gaussian beams of circular polarization. It is demonstrated that under variation parameters the terminal dynamic picture undergoes a sequence of transitions leading to off-axial limit-cycle attractors. The off-axial limit-cycle attractors can be achieved both by varying the control beam power or by selecting particles of the proper size. The off-axial limit cycle attractor may coexist with a fixed-point attractor on the beam axis, see Fig.~\ref{fig4}a, or a $\lambda/4$ longitudinal shift of equilibrium position, see Fig.~\ref{fig4}a. The findings reported may be of use for engineering complex dynamics of levitated particles.

\section*{Acknowledgments}
The work was supported by Russian Science Foundation Grant No. 22-12-00070-P.

\bibliographystyle{apsrev4-2}
\bibliography{DNMaksimov}

\end{document}